\documentclass[aps,pra,reprint,superscriptaddress]{revtex4-2}

\usepackage{graphicx}
\usepackage{xcolor}
\usepackage{siunitx}
\usepackage{ulem}
\usepackage{amsmath}
\usepackage{braket}
\usepackage{hyperref}
\usepackage{subcaption}
\usepackage{amsfonts}
\usepackage{amssymb}
\usepackage{caption}
\usepackage{float}
\usepackage[english]{babel}

\newcommand{\orcid}[1]{\href{https://orcid.org/#1}{\includegraphics[width=8pt]{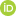}}}

\begin{document}

\title{Correcting for additive noise and fluctuations in correlation functions}

\author{Benedikt Saalfrank}
\thanks{These authors contributed equally to this work.}
\affiliation{Institut f\"{u}r Angewandte Physik, \href{https://ror.org/05n911h24}{Technical University of Darmstadt}, Schlo\ss gartenstra\ss e 7, 64289 Darmstadt, Germany}
\author{Yoan Spahn}
\thanks{These authors contributed equally to this work.}
\affiliation{Institut f\"{u}r Angewandte Physik, \href{https://ror.org/05n911h24}{Technical University of Darmstadt}, Schlo\ss gartenstra\ss e 7, 64289 Darmstadt, Germany}
\author{Chih-Tian Ho}
\author{Ite A. Yu}
\affiliation{Department of Physics, \href{https://ror.org/00zdnkx70}{National Tsing Hua University}, Hsinchu 300044, Taiwan}
\affiliation{National Center for Excellence in Quantum Information Science and Engineering, \href{https://ror.org/00zdnkx70}{National Tsing Hua University}, Hsinchu 300044, Taiwan}
\author{Thorsten Peters}
\affiliation{Institut f\"{u}r Angewandte Physik, \href{https://ror.org/05n911h24}{Technical University of Darmstadt}, Schlo\ss gartenstra\ss e 7, 64289 Darmstadt, Germany}
\email[]{thorsten.peters@physik.tu-darmstadt.de}

\date{\today}

\begin{abstract}
Correlations of random variables are measured all across physics and are standard measures when it comes to the characterization of many-body systems. 
These correlations are often quantified by the normalized $k^\mathrm{th}$-order correlation functions $g^{(k)}(x_1,\ldots x_k)$. 
Their measurements are, however, prone to noise and fluctuations of their arguments. 
Noise correction methods exist only for special cases, limited to low orders $k$ and/or equal arguments. 
We here generalize and investigate in detail the correction for arbitrary additive noise in the normalized correlation functions for arbitrary order and arguments. The correction is based on the subtraction of noise cumulants to which other correction methods found in the literature can be traced back.
Additionally, we investigate how a random jitter in the arguments of the random variables can be removed by means of deconvolution.
We then demonstrate both corrections experimentally for various second-order correlation functions of classical and non-classical light fields, recovering the noise-free correlations down to signal-to-noise ratios of 0.35–1.4 depending on the detection method. By using Monte Carlo simulations to reproduce the experimental results we determine the measured statistical uncertainties required for a given precision of the corrections.
\end{abstract}

\maketitle

\section{Introduction}\label{sec:intro}
Measuring correlations of random variables via correlation functions (CFs) \cite{StuartOrd2009} is one of the most potent ways to access stochastic properties of observables across physics. Such measurements are usually affected by additive noise. Also, random fluctuations in the observables' arguments, which we refer to as jitter, can distort the CFs further.
Application examples span a wide range of fields, including stellar interferometry \cite{HBT56, HBT56a, ABA20, ABC20, ZVZ24}, femtoscopy in particle and nuclear physics \cite{GGL60, LPS05}, ultracold atoms \cite{FWG05, SHP05, JMH07, DMH13a, SKK17, HDM11}, mesoscopic conductors \cite{HOH99, OKL99, LLL96, GLS06}, microwave photons \cite{SBF10, BLE11, EBL11}, fluorescence correlation spectroscopy \cite{MEW72, K74, PHW93, DBZ05, EG05}, laser physics \cite{CKA69,MM70,AKM76}, dynamic light and x-ray scattering \cite{SNM91, MFR16}, and cosmology \cite{P80,PC20}.

\begin{figure}[ht]
    \centering
    \includegraphics[width=1\columnwidth]{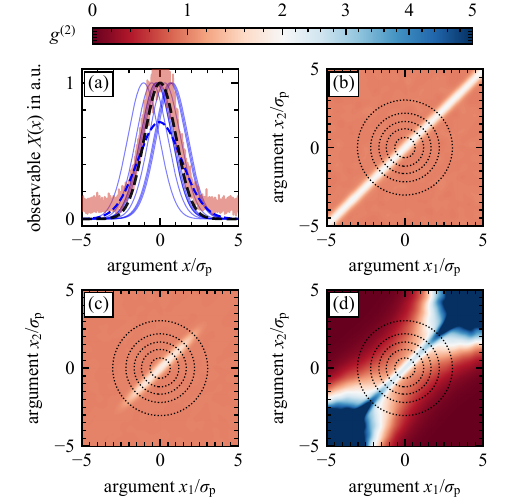}
    \caption{Numerical illustration of the effect of additive noise and jitter on the second-order ACF of a random variable $X(x)=X_0\exp{(-x^2/(2\sigma_p^2))}$ with Bose-Einstein distributed $X_0$. Amplitude noise exhibits Poisson statistics with a mean value of $\sigma_a$ and jitter exhibits a normal distribution of width $\sigma_j$. (a) Mean distribution envelope without jitter (black dashed) and additive amplitude noise for $\sigma_a=0.1\langle X_0\rangle$ (red). Single realizations with jitter (light blue) and their mean
    (blue, dashed) for $\sigma_j=\sigma_p$. (b)  Jitter and amplitude noise free $g^{(2)}(x_1,x_2)$. Contour lines indicate the mean distribution shape without jitter. (c) $g_X^{(2)}(x_1,x_2)$ with amplitude noise and a correlation width $\chi_\mathrm{c}$ of $\sigma_\mathrm{p}$ (peak SNR of 10). (d) $g_X^{(2)}(x_1,x_2)$ including jitter.
    }
    \label{fig:noise_demo}
\end{figure}

Figure~\ref{fig:noise_demo} illustrates the effect of additive noise and jitter on the second-order autocorrelation function (ACF) $g_X^{(2)}(x_1,x_2)=\langle X(x_1)X(x_2)\rangle/\langle X(x_1)\rangle\langle X(x_2)\rangle$, where  $X(x)$ is a random variable exhibiting a Gaussian shape of width $\sigma_\mathrm{p}$ with mean peak amplitude $\langle X_0\rangle$ [black dashed line in Fig.~\ref{fig:noise_demo}(a)]. 
The shape was chosen to allow for a visualization of different signal-to-noise ratios (SNRs) and jitter of the arguments in a single plot.
The amplitude $X_0$ follows a Bose-Einstein distribution in each realization, i.e., $g_X^{(2)}(x,x) = 2$, and a correlation width $\chi_\mathrm{c}$ comparable to $\sigma_\mathrm{p}$. Thus, its two-point ACF equals two for equal points, however small $\langle X(x)\rangle$, and approaches one for $|x_1-x_2|>\chi_\mathrm{c}$ [Fig.~\ref{fig:noise_demo}(b)]. Adding Poissonian noise $N(x)$ with $g_N^{(2)}(x,x)=1$ and $\langle N\rangle = 0.1 \langle X_0\rangle$ [light red lines in Fig.~\ref{fig:noise_demo}(a)] results in a peak SNR of $R=10$ and pulls the ACF towards $g_N^{(2)}=1$ wherever $\langle X(x)\rangle \lesssim \langle N(x)\rangle$ [Fig.~\ref{fig:noise_demo}(c)]. Thus, the correct correlations of the signal can only be measured where the SNR $R\gg1$. 
Adding instead a jitter $\Delta$ to the argument $x$ following a normal distribution of width $\sigma_j=\sigma_p$ and $\langle\Delta\rangle=0$, displaces each realization [light blue lines in Fig.~\ref{fig:noise_demo}(a)], so that the mean signal is broadened and lowered [blue dashed line in Fig.~\ref{fig:noise_demo}(a)]. This produces apparent superbunching, $g_X^{(2)}(x,x)>2$, for equal points where $R\lesssim 1$ and apparent anticorrelations, $g_X^{(2)}(x_1,x_2)<1$, for $|x_1-x_2| > \chi_c$ [Fig.~\ref{fig:noise_demo}(d)]. Thus, the correct CF of $X(x)$ can only be measured directly for $\sigma_j\ll\sigma_p$. 
Noise and jitter therefore have to be accounted for when measuring CFs.

Although corrections exist for some of the situations mentioned before \cite{BBP00,CKA69,MM70,ABA20, ABC20,MKH16,UPR20,SBF10,BLE11,EBL11,LPS05,PC20,HCB13}, 
they are tailored to the respective noise statistics, detection scheme, or limited to specific correlation orders or equal arguments $x_i$. 
Despite the physical diversity, the mathematics is similar. Noise adds independent contributions to the measured quantities, which dilute the correlations of the signal of interest and add correlations of their own, and jitter smears them out.
Hence, many existing corrections fundamentally rest on the same principle: removing the mean and/or correlations of the noise and deconvolving with the jitter or resolution distribution. They only differ in the case to which they are applied.
Out of the aforementioned works, Chang \textit{et al.} \cite{CKA69}, were the first who employed (normalized) cumulants \cite{StuartOrd2009} of measured photoelectron signals of laser light near threshold to correct for detector dead time, counting time, and noise in the equal-time CFs up to fourth order. Expressing correlations through cumulants turns out to be very powerful. As cumulants of order $k$ represent correlations beyond accidental and lower order correlations, additional correlations of, e.g., noise can be removed using this formalism.

We here extend and investigate the cumulant and deconvolution approach for normalized CFs of any order, at any set of points, and for arbitrary noise statistics and mean. Previous correction methods follow as special cases.
The only prerequisites are that the noise is independent of the signal of interest, its statistics can be measured separately, and that the jitter distribution is known or can be measured.
We test the corrections experimentally for optical fields, where the normalized $k^\mathrm{th}$-order intensity CFs \cite{G63} are commonly used for their characterization.
Specifically, we demonstrate the ACF correction for super-Poissonian light with additive Poissonian noise, detected by single-photon counting modules (SPCMs), for Poissonian light subject to the electronic noise of an analog avalanche photodiode (APD), for a pulsed super-Poissonian field subject to a controlled timing jitter, and for the crosscorrelation function (CCF) of a biphoton source. Each ACF measurement is accompanied by a Monte Carlo simulation of the very experiment, which we use to analyze the statistics required for the corrections.


The manuscript is structured as follows. We derive in Sec.~\ref{sec:theory} the corrections for additive intensity noise (Sec.~\ref{sec:intensityNoise}) and jitter (Sec.~\ref{sec:temporalfluctuations}). Then we present in Sec.~\ref{sec:experiment} the experimental results for additive noise (Sec.~\ref{sec:expNoise}) and jitter (Sec.~\ref{sec:expJitter}), each followed by a brief discussion of their numerical and statistical limits obtained by simulation of the experiment. We then conclude in Sec.~\ref{sec:conclusion}. 
The appendices contain a discussion of noise correction applied to the first-order CF (App.~\ref{sec:g1Theory}), additional examples for noise correction (App.~\ref{sec:App:furtherExamples}), details on the deconvolution (App.~\ref{sec:deconvolution}) and the numerical simulations (App.~\ref{sec:App:numerics}).

\section{Theory}\label{sec:theory}

For $k$ random variables $X_1(x_1),\ldots,X_k(x_k)$, the normalized $k^\mathrm{th}$-order CFs ($k\geq2$) are defined as \cite{BendatPiersol2010}
\begin{equation}
    g_X^{(k)}(x_1,\ldots,x_k)=\frac{\left\langle\prod_{i=1}^kX_i(x_i)\right\rangle}{\prod_{i=1}^k\langle X_i(x_i)\rangle}\equiv\frac{G^{(k)}(x_1,\ldots,x_k)}{\prod_{i=1}^kG^{(1)}(x_i)},\label{eq:gkGeneral}
\end{equation}
where a single realization corresponds to a draw of $X_i$ at all points, and $\langle\ldots\rangle$ denotes the ensemble average over multiple realizations. $G^{(k)}$ are the unnormalized CFs, and $G^{(1)}(x_i)=\langle X_i(x_i)\rangle$. 
These variables can be intensities, photon or particle numbers, or detector voltages, recorded at points $x_i$, which can be times, positions, momenta, or any other quantity over which they are distributed.
For optical fields, e.g., with $X_i$ being the intensity at detector $i$ and $x_i=t_i$ the detection time, Eq.~\eqref{eq:gkGeneral} corresponds to the normally-ordered intensity CF of Glauber \cite{G63}.
If all $X_i$ refer to the same variable, the CF is termed ACF. For different variables, it is termed CCF.
 


\subsection{Correcting for additive noise}\label{sec:intensityNoise}

We now consider as random variable a measured signal $I(x)$, composed of the noise-free signal $S(x)$ and additive noise $N(x)$,
\begin{equation}
    \label{eq:additiveNoiseDef}
    I(x) = S(x) + N(x),
\end{equation}
which are statistically independent of each other, i.e., their joint distributions factorize at any set of points.

Following the formalism and principles introduced in \cite{CKA69} and before proceeding to the actual correction for additive noise in the CFs, we start with a brief review of moments and cumulants that will be required later on.

\subsubsection{Moments and cumulants}\label{sec:cumulants}

For a fluctuating quantity $X(x)$ (here: $I$, $S$, or $N$), the $m^\mathrm{th}$-moment is given by $\langle X^m\rangle$. The \textit{cumulants} $\kappa^{(m)}$ are defined through the logarithm of the moment-generating function \cite{StuartOrd2009},
\begin{equation}
    \ln\langle e^{\xi X}\rangle=\sum_{m=1}^\infty \kappa^{(m)}\frac{\xi^m}{m!}.
\end{equation}
The first three are the familiar mean and variance, and the third central moment,
\begin{equation}
    \kappa^{(1)}=\langle X\rangle,\quad
    \kappa^{(2)}=\langle (X-\langle X\rangle)^2\rangle,\quad
    \kappa^{(3)}=\langle (X-\langle X\rangle)^3\rangle .
\end{equation}
Loosely speaking, the cumulant of order $m$ describes the part of the $m^\mathrm{th}$ moment that is not already contained in the lower orders.
Going beyond \cite{CKA69}, cumulants can also be generalized to multiple points $x_i$. The joint cumulant $\kappa(x_1,\ldots,x_m)$ is the coefficient of $\xi_1\cdots\xi_m$ in the expansion of $\ln\langle \exp[\sum_i\xi_iX(x_i)] \rangle$ and describes the genuinely joint fluctuations at points $x_1,\ldots,x_m$. 
Up to third order, the cumulants read
\begin{align}
    \kappa(x_1) &= \langle X_1 \rangle.\nonumber\\
    \kappa(x_1,x_2)&=\langle X_1X_2\rangle-\langle X_1\rangle\langle X_2\rangle,\nonumber\\
    \kappa(x_1,x_2,x_3)&=\langle X_1X_2X_3\rangle-\langle X_1X_2\rangle\langle X_3\rangle-\langle X_1X_3\rangle\langle X_2\rangle\nonumber\\
    &\quad-\langle X_2X_3\rangle\langle X_1\rangle+2\langle X_1\rangle\langle X_2\rangle\langle X_3\rangle,\label{eq:cumulants}
\end{align}
with $X_i=X(x_i)$ and, $\kappa(x_1,x_2)$ being the covariance.
Conversely, every moment is a sum over all ways of splitting the points into groups with a cumulant for each group,
\begin{equation}
    \langle X_1\cdots X_k\rangle=\sum_{\pi}\prod_{B\in\pi}\kappa(x_B).\label{eq:momentCumulant}
\end{equation}
Here, $\pi$ runs over all partitions of $\{1,\ldots,k\}$ into non-empty blocks $B$, and $x_B$ are the points in block $B$. For $k=2$, e.g., this becomes $\langle X_1X_2\rangle=\kappa(x_1,x_2)+\kappa(x_1)\kappa(x_2)$.
Using Eq.~\eqref{eq:momentCumulant}, we can now write Eq.~\eqref{eq:gkGeneral} in terms of cumulants, i.e.,
\begin{equation}
    g_X^{(k)}(x_1,\ldots,x_k)=\frac{\sum_{\pi}\prod_{B\in\pi}\kappa(x_B)}{\prod_{i=1}^k \kappa(x_i)}.\label{eq:gkCumulantGeneral}
\end{equation}
The value in expressing CFs through cumulants will become clear later when considering the following two of their properties \cite{StuartOrd2009}:
\begin{enumerate}
    \item[(i)] \textit{Additivity.} If $X_i = X_i^{(1)}+X_i^{(2)}$ is composed of statistically-independent quantities $X_i^{(1,2)}$, the generating function factorizes. Thus, its logarithm, and hence every cumulant, is a sum: $\kappa_X=\kappa_{X^{(1)}+X^{(2)}}=\kappa_{X^{(1)}}+\kappa_{X^{(2)}}$, for every order and set of points $x_i$.
    \item[(ii)] \textit{Shift invariance.} Adding a deterministic function to $X$, e.g., $-\langle X(x)\rangle$ changes only its mean; all joint cumulants of order $m\geq2$ remain unchanged.
\end{enumerate}


\subsubsection{Additive noise and cumulants}\label{sec:noiseEffect}
Using property (i), one can easily see that the effect of additive noise on the joint cumulants is simply additive, i.e.,
\begin{equation}
    \kappa_I(x_1,...,x_m) =\kappa_S(x_1,...,x_m)+\kappa_N(x_1,...,x_m)
    \label{eqn:addingCumulants},
\end{equation}
for every order $m=1,2,...$. 
We now define the normalized cumulants
\begin{equation}
    \gamma_X(x_B)=\frac{\kappa_X(x_B)}{\prod_{i\in B} \kappa_X(x_i)},
\end{equation}
where, $X\in\{S, N, I\}$. Those normalized cumulants are connected to the normalized CFs through
\begin{equation}
    g^{(k)}_X(x_1,\ldots,x_k) = \sum_\pi\prod_{B\in\pi}\gamma^{(|B|)}_X(x_B) + \gamma_X(x_1,\ldots,x_k),
    \label{eq:gk_gamma_dependency}
\end{equation}
where $\pi$ runs over all partitions of $\{1,...,k\}$ into non-empty, \textit{proper} subsets (i.e., $B\neq\{1,...,k\}$). Note that this is a recursive formula.
Thus, the normalized cumulants represent the excess correlations beyond the coincidental correlations.

Defining the SNR $R_i=R(x_i)=\langle S_i\rangle/\langle N_i\rangle=\kappa_S(x_i)/\kappa_N(x_i)$ and dividing Eq.~\eqref{eqn:addingCumulants} by $\prod_{i\in B} \kappa_I(x_i)$ with $ \kappa_I(x_i) =\kappa_N(x_i)(1+R_i)$ shows what noise does to the measured correlations of every order $m\geq2$,
\begin{equation}
    \gamma_I(x_B)=\prod_{i\in B}\frac{R_i}{1+R_i}\,\gamma_S(x_B)+\prod_{i\in B}\frac{1}{1+R_i}\,\gamma_N(x_B).\label{eq:kappaForward}
\end{equation}
The measured cumulants are a weighted mixture of those of the signal and noise, with weights set by the SNR alone.
This separates the two effects of the noise. Its \textit{mean}, $\kappa_N(x_i)$, only dilutes the cumulants of the signal by a factor $R/(1+R)=\kappa_S/(\kappa_N+\kappa_S)$ per argument, but does not add a term of its own. Its \textit{fluctuations}, i.e., its cumulants of order $m\geq2$, however, add to the cumulants of same order by a factor $1/(1+R)=\kappa_N/(\kappa_N+\kappa_S)$.
For $R\gg1$ ($R\ll1$) the signal (noise) is dominating the measured cumulants. For Poisonian noise ($\kappa_N=0$), the excess correlation of the signal is merely diluted by $[R/(1+R)]^2$, so that $\kappa_I \to 0$ for $R \to 0$.

\subsubsection{Correcting for additive noise}
\label{sec:noiseCorrection}

\begin{figure}[ht]
    \centering
    \includegraphics[width=1\columnwidth]{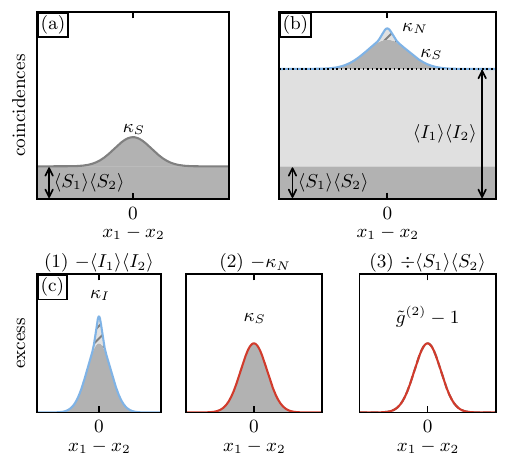}
    \caption{Illustration of noise correction in the ACF for $k=2$. (a) Pair coincidences vs their separation $x_1-x_2$ for the noise-free signal alone: Total coincidences are composed of accidental coincidences $\langle S_1\rangle\langle S_2\rangle$ (flat floor) and the excess of correlated coincidences, $\kappa_S$. (b) With additive noise (blue), the accidental floor rises to $\langle I_1\rangle\langle I_2\rangle = \langle S_1\rangle\langle S_2\rangle+\langle S_1\rangle\langle N_2\rangle+\langle N_1\rangle\langle S_2\rangle+\langle N_1\rangle\langle N_2\rangle$, while the excess of the signal is unchanged. Correlated noise adds an excess $\kappa_N$ of its own (hatched area). (c) Correction steps: (1) Subtracting all accidentals $\langle I_1\rangle\langle I_2\rangle$ yields $\kappa_I=\kappa_S+\kappa_N$. (2) Subtracting the independently measured $\kappa_N$ yields $\kappa_S$. (3) Normalizing by the accidentals of the signal alone, $\langle S_1\rangle\langle S_2\rangle$, yields $g_S^{(2)}-1$, identical to the noise-free value of (a).}
    \label{fig:schematic_correction}
\end{figure}

Having expressed the measured (noisy) cumulants as a sum of cumulants of the noise-free signal and the noise, we can now invert Eq.~\eqref{eq:kappaForward} to obtain the noise-free normalized cumulants at arbitrary points $x_B$,
\begin{equation}
    \gamma_S(x_B)=\frac{\gamma_I(x_B)\prod_{i\in B}[1+R_i]-\gamma_N(x_B)}{\prod_{i\in B}R_i}.\label{eq:kappaCorr}
\end{equation}
The correction of the CFs $g^{(k)}_I(x_B)$ follows directly from Eq.~\eqref{eq:gk_gamma_dependency}.
The effect of Eq.~\eqref{eq:kappaCorr} is illustrated in Fig.~\ref{fig:schematic_correction}(c) for second order.
In terms of normalized two-point CFs, Eq.~\eqref{eq:kappaCorr} gives for $k=2$
\begin{equation}
\begin{split}
    g_S^{(2)}(x_1,x_2)=&\frac{1}{R_1R_2}\Big[(1+R_1)(1+R_2)\,g_I^{(2)}(x_1,x_2)\\
    &-g^{(2)}_N(x_1,x_2)-R_1-R_2\Big],\label{eq:g2ktnzn}
\end{split}
\end{equation}
with $g^{(2)}_\mathrm{I,N}$ being the measured CF and that of the noise, respectively. 
For Poissonian noise ($g^{(2)}_N=1$) and $R_1=R_2=R$, Eq.~\eqref{eq:g2ktnzn} reduces to the background correction presented in \cite{BBP00} for single-emitter measurements, $g_S^{(2)}-1=(g_I^{(2)}-1)/\rho^2$ with the signal fraction $\rho=R/(1+R)$ of the total counts.

\subsubsection{Discussion and remarks}\label{sec:remarks}

With Eq.~\eqref{eq:kappaCorr} [combined with Eq.~\eqref{eq:gk_gamma_dependency}] we derived a generally applicable formula to correct for additive noise in CFs. It can be applied to different physical situations and to any order $k$. For instance, when optical fields are considered, it can be used to correct for noise in the ACF of a single light field, split into multiple detection modes, or in the CCF of two (multiple) light fields. 
Other CFs, such as the conditional ACF used to characterize heralded single-photon sources, are corrected in the same way. The first-order CF is treated in App.~\ref{sec:g1Theory}, as it applies only to random variables that exhibit interference, such as, e.g., light fields.
For a noise correlation time much shorter than that of the signal, an alternative estimate of the zero-delay CF is described in App.~\ref{sec:interpolation}.
When noise and signal are correlated, e.g., because both are linked by the same generation process, or the noise depends on the signal itself, property (i) is violated: the cumulants of $I$ then contain additional joint cumulants of signal and noise, $\kappa(S_i N_j)$. In principle, such noise can be removed as well by subtracting them in Eq.~\eqref{eqn:addingCumulants}, provided these joint cumulants are known.

The form of Eq.~\eqref{eq:kappaCorr} also shows which properties of the noise matter at all. Poissonian noise
has no joint cumulants of order $m\geq2$ between different points. It thus only acts through dilution at every order. Gaussian noise, e.g., has only a second-order cumulant, so that only its covariance has to be subtracted at every order $k$. Moreover, each order is amplified by $\prod_{i\in B}[1+R(x_i)]/R(x_i)$, which sets the statistical cost of the correction at small SNRs. Statistical errors of the lower-order CFs enter the higher-order CFs through Eq.~\eqref{eq:gkCumulantGeneral}, so that the uncertainty grows with $k$.

Finally, we note that Eqs.~\eqref{eq:kappaForward}--\eqref{eq:g2ktnzn} presuppose $\langle N(x) \rangle \neq 0$. For noise of vanishing mean, $\langle N(x)\rangle=0$, neither $R=\langle S\rangle/\langle N\rangle$ nor $\gamma_N$ are defined. This situation occurs, e.g., for avalanche photodiodes (APDs) operated in non-binary mode at larger light levels, whose amplified output is electronically offset-corrected, leaving electronic noise of zero mean, or for numerical simulations of dynamic systems with small signals at late times. 
In this case, Eq.~\eqref{eqn:addingCumulants} holds unchanged: the first-order term vanishes, i.e., there is no dilution, $\langle I\rangle=\langle S\rangle$. 
In Eq.~\eqref{eq:kappaForward}, however, division by $\kappa_N(x_i)$ has to be avoided by not forming $R_i$ and $\kappa_{N_i}$, yielding
\begin{equation}
    g_S^{(2)}(x_1,x_2)= g_I^{(2)}(x_1,x_2)-\frac{\kappa_N(x_1,x_2)}{\kappa_S(x_1)\kappa_S(x_2)}.\label{eq:g2_tau_noise}
\end{equation}
For equal points, $\kappa_N(x=x_1=x_2)$ corresponds to the variance of the noise $\sigma_N^2(x)$. We can then define the SNR via its standard deviation $R=\langle S\rangle/\sigma_N$. Then, the noise term in Eq.~\eqref{eq:g2_tau_noise} equals $1/R^2(x)$ and the noise-free CF is
\begin{equation}
    g_S^{(2)}(x)= g_I^{(2)}(x) - \frac{1}{R^2(x)}.\label{eq:g2ForwardZN}
\end{equation}
Thus, for $\langle N\rangle=0$, the noise does not dilute the signal correlations but only adds its own. In contrast to $\langle N\rangle\neq0$, the measured $g^{(2)}$ therefore grows without bound for $R \to 0$. Thus, wherever the signal vanishes, e.g., in the wings of a pulsed signal, one has to be very careful when interpreting the data. 
For white noise that is uncorrelated between different points, $\kappa_N(x_1,x_2)=0$ for $x_1\neq x_2$, and only the equal-point CF is affected.
An experimental investigation of vanishing mean noise is presented in App.~\ref{sec:apd}.
As a final remark, we note that any additive noise can be brought to the form $\langle N\rangle=0$. Subtracting the mean noise from the data, $I'=I-\langle N\rangle$, changes only the first-order cumulant [property (ii)] and leaves zero-mean noise $N'=N-\langle N\rangle$ with unchanged cumulants of order $m\geq2$. Equation~\eqref{eq:g2_tau_noise} applied to $I'$ is therefore identical to Eq.~\eqref{eq:g2ktnzn} applied to $I$.
The distinction between $\langle N\rangle\neq0$ and $\langle N\rangle=0$ thus matters only for the \textit{uncorrected} CFs.

\subsection{Correcting for jitter}\label{sec:temporalfluctuations}
Besides additive noise, a random displacement of the argument of the signal, which we term jitter, affects the CFs when it becomes comparable to the scale on which $S(x)$ varies, e.g., a timing jitter of pulsed signals, a shot-to-shot position fluctuation of an imaged object, or the finite resolution of a measurement \cite{DCI09,CAV17}. This is illustrated in Fig.~\ref{fig:noise_demo}(d). 
Although a jitter results in additive noise-like fluctuations of the signal at a fixed point $x$, the method described in Sec.~\ref{sec:intensityNoise} cannot remove them unless $S(x)$ is accurately known. However, these fluctuations are dependent on the signal shape $S(x)$ itself making it challenging to determine them if the signal shape is not exactly known. We therefore describe a different method.

Below, quantities with a subscript J include jitter and those without denote the jitter-free case. 
We assume initially that there is no additive noise [$N(x)\equiv 0$] and that in every realization the argument of the signal is displaced by a random $\Delta$, $S_\mathrm{J}(x)=S(x-\Delta)$, independent of $S$, with $\langle\Delta\rangle=0$ and probability distribution $j(\Delta)$.
Using the unnormalized CFs introduced in Eq.~\eqref{eq:gkGeneral}, the jitter-free $G^{(k)}$ are related to $G_\mathrm{J}^{(k)}$ via
\begin{widetext}
\begin{equation}
\begin{aligned}
    G^{(k)}_\mathrm{J}(x_1,x_2,...,x_k)&=\int G^{(k)}(x_1-\Delta,x_2-\Delta,...,x_k-\Delta)\, j(\Delta)\,\mathrm{d}\Delta\\
    &=\int\!\!\cdots\!\!\int G^{(k)}(x_1-\Delta_1,...,x_k-\Delta_k)\, j(\Delta_1)\,\delta(\Delta_1-\Delta_2)\cdots\delta(\Delta_1-\Delta_k)\,\mathrm{d}\Delta_1\cdots\mathrm{d}\Delta_k\\
    &=(G^{(k)}*\breve{j})(x_1,x_2,...,x_k),\label{eq:GlauberCF}
\end{aligned}
\end{equation}
\end{widetext}
where we defined the $k$-dimensional jitter distribution $\breve{j}(x_1,...,x_k)=j(x_1)\,\delta(x_1-x_2)\cdots\delta(x_1-x_k)$ in order to write the averages as convolutions denoted by $*$. This describes a jitter common to all points of a single realization, such as for a timing jitter of a whole pulse. 
More generally, the displacements $\Delta_1,\ldots,\Delta_k$ of the $k$ arguments can follow any joint distribution $p(\Delta_1,\ldots,\Delta_k)$, e.g., independent displacements, $p=\prod_i j(\Delta_i)$, for a finite resolution of each detected point. Equation~\eqref{eq:GlauberCF} then holds with $\breve j$ replaced by $p$, and the denominators below are convolved with their one-point marginals. The CFs including jitter are thus a ratio of individually convolved unnormalized CFs,
\begin{equation}
    g_\mathrm{J}^{(k)}(x_1,...,x_k) = \frac{(G^{(k)}*\breve{j})(x_1,...,x_k)}{\prod_{i=1}^k (G^{(1)}*j)(x_i)},
\end{equation}
and the jitter-corrected CFs are obtained by a corresponding deconvolution, denoted by $*^{-1}$,
\begin{equation}
    g_S^{(k)}(x_1,...,x_k) = \frac{(G_\mathrm{J}^{(k)}*^{-1}\breve{j})(x_1,...,x_k)}{\prod_{i=1}^k (G_\mathrm{J}^{(1)}*^{-1} j)(x_i)}. \label{eq:gkjf}
\end{equation}

\paragraph*{Discussion.}
As for additive noise, the correction requires knowledge of the perturbation, here the jitter distribution $j(\Delta)$. We distinguish two cases. In the first case, $j$ is known, e.g., from a calibration of the detector or trigger timing \cite{ECL21,ACG23}, from a timing measurement of each realization \cite{HCB13}, or from a model of the process that causes the jitter. In the second case, $j$ is unknown and has to be estimated from the measurement itself, e.g., from the arrival times of the signal in each realization; for details see Sec.~\ref{sec:expJitter}.
The convolution also explains the off-diagonal behavior of $g^{(2)}_\mathrm{J}(t_1,t_2)$ in Fig.~\ref{fig:noise_demo}(d): $\breve j$ is nonzero only along the diagonal $x_1=x_2$, so it broadens $G^{(2)}$ exclusively along the diagonal and leaves the antidiagonal ($x_1+x_2=\mathrm{const.}$) unaffected, whereas the denominator is broadened along $x_1$ and $x_2$ alike, i.e., along both diagonal and antidiagonal. The ratio therefore approaches zero for large separations on the antidiagonal.
In practice we employ the Richardson-Lucy (RL) algorithm \cite{R72,L74} with separate iteration numbers for numerator and denominator, chosen from the jittered data alone, without a jitter-free reference. We use this specific algorithm since it conserves the amount of information, e.g., the total number of photons in the deconvolved signal, preserves its positivity and there are no parameters except from the number of iteration steps that have to be tuned. Details are given in App.~\ref{sec:deconvolution}.

\subsection{Combined noise and jitter}
So far, we considered correcting for either additive noise or jitter. Both effects can, however, occur simultaneously and one could ask whether the corrections can still be applied. This is indeed the case. Noise and jitter corrections act on the unnormalized CFs. For noise that is independent of the signal and not displaced along with it, e.g., detector noise or background light, the cumulants of the jittered data are those of the jittered signal plus those of the noise, $\kappa_{I_\mathrm{J}}=\kappa_{S_\mathrm{J}}+\kappa_N$ with $\kappa_N$ measured under the same conditions. The noise can therefore be removed first via Eq.~\eqref{eqn:addingCumulants}, giving $G^{(k)}_\mathrm{J}$ and $G^{(1)}_\mathrm{J}$ of the signal. Then, numerator and denominator can be deconvolved via Eq.~\eqref{eq:gkjf}. Noise displaced together with the signal instead has to be subtracted after the deconvolution. For noise with the same statistics at all points, which the jitter leaves unchanged, both sequences are equivalent for an exact deconvolution and approximately so for the RL deconvolution.

\section{Experiment and Simulation}\label{sec:experiment}
In the following, we experimentally demonstrate and investigate the noise correction techniques derived in Sec.~\ref{sec:theory} for several second-order CFs of light fields. 
Second-order CFs are the most prevalently-employed CFs as they require the least technical effort and acquisition time to measure with sufficient statistical uncertainty. Although not shown, we also verified the noise correction for third order showing the expected behavior.
We employ a pseudo-thermal light source of super-Poissonian statistics to analyze the intensity-noise and temporal-jitter correction for the ACF using binary detectors. To analyze the CCF noise correction, we employ a biphoton source \cite{CHH22}.  
An experimental investigation of the intensity-noise correction for Poissonian light subject to electronic noise of a non-binary detector can be found in App.~\ref{sec:apd}.

\subsection{Experimental setup and data analysis}\label{sec:setup}
\paragraph*{Signal and noise generation.}
To test the corrections for the ACF we employ a pseudo-thermal light source as the noise-free signal $S$ and coherent laser light as Poissonian noise $N$. We generate the pseudo-thermal light by sending a laser beam through a rotating phase-diffusion plate and coupling the scattered light, at an angle of $\approx 8^\circ$ from the incident beam, into a single-mode fiber. This provides light with a coherence time of $\tau_\mathrm{c} \approx \SI{7}{\micro\second}$, long enough for its intensity fluctuations to be resolved with single-photon counters (dead times of \SIrange{20}{30}{\nano\second}) or by analog detectors with bandwidths in the \si{\mega\hertz} range.

The fiber guiding the pseudo-thermal light is connected to one of the two input ports of a $2 \times 1$ fiber coupler while an independent coherent laser source (linewidth $\lesssim \SI{1}{\mega\hertz}$) is connected to the other port. The output of the coupler, containing the combined signal and noise $I=S+N$, is connected to a double Hanbury Brown-Twiss (HBT) setup (see App.~\ref{sec:App:noise_numerics}) with SPCMs (Excelitas, SPCM-ARQ-13) as detectors whose counts are digitalized by a time tagger (Swabian Instruments, TimeTagger 20). 
The mean noise rate is constant in time and well above the dark-count rate of the detectors. The SNR is varied through the signal photon rate only, so that the noise statistics are not changing.
We create pulsed signals $S(t)=S_0 \exp(-t^2/2\sigma_\mathrm{p}^2)$ of $\sigma_\mathrm{p}=\SI{17.5}{\micro\second}=2.5\,\tau_\mathrm{c}$ by amplitude modulation of the pseudo-thermal light with an acousto-optic modulator (AOM). The AOM is controlled by an arbitrary waveform generator. A bin width of $\SI{800}{\nano\second}$, well within the coherence time, was used for the analysis of all SPCM data, with and without noise or jitter.
For the jitter measurements, the pulse delay of each realization is drawn randomly from a normal distribution of width $\sigma_\mathrm{j}$. A jitter-free measurement serves as reference.
To test the case of zero-mean noise, we replace the HBT setup by a non-binary APD (Laser Components, SAR500H2), recorded with an oscilloscope (KeySight, InfiniiVision DSOX2024A), and use a coherent laser pulse as signal (see App.~\ref{sec:apd}). 

\paragraph*{Data analysis.}
All SPCMs see the same field, so the ACF is measured as in a standard HBT measurement between distinct detectors only, i.e., from the available cross-pairs $(i,j)$. Consequently, dead time and afterpulsing create no correlations between distinct detectors, and the detection shot noise only affects the statistical uncertainty. For each pair we first form $\langle n_i(t_1)n_j(t_2)\rangle$ and $\langle n_i(t_1)\rangle\langle n_j(t_2)\rangle$ over the realizations with $n_i(t_i)$ being the number of counts of detector $i$ at time $t_i$. Then we subtract the noise covariance from the measured covariance $\langle n_in_j\rangle-\langle n_i\rangle\langle n_j\rangle$, and sum these covariances and the products of the mean signals $\langle S_i(t_1)\rangle\langle S_j(t_2)\rangle$ over the pairs before dividing [Eqs.~\eqref{eqn:addingCumulants} and \eqref{eq:gkCumulantGeneral}]. The background is constant in time and determined from signal-free windows of the same records, which provide its mean per detector and its covariance per detector pair. It comprises everything that is not signal, i.e., the added noise light and the dark counts of the detectors, which are thus corrected together; the noise-free reference is corrected in the same way for its dark counts alone. Uncertainties are obtained by bootstrapping over the realizations.

\paragraph*{Reference signal.} The corrections are tested against a noise-free (or jitter-free) measurement of the same source. Evaluated bin by bin, its CF carries a statistical error of its own, which grows towards the wings of the pulse, where fewer coincidences are recorded, and which would enter every comparison as much as the error of the tested data. We therefore use that the source is stationary and the pulse envelope deterministic: the envelope cancels in the normalization, so that the noise-free CF depends only on the delay. We estimate $ g^{(2)}_\mathrm{ref}(\tau)$ from the reference measurement by averaging along each diagonal $t_2-t_1=\tau$ within the pulse (mean signal above $10\%$ of its maximum). This gives $g^{(2)}_\mathrm{ref}(\tau=0)=1.86(1)$, i.e., a relative uncertainty of $0.5\%$, against $\approx2\%$ for a single bin at the pulse center and more in the wings. This way, the statistical floor of a comparison is set by the tested data alone. In the jitter measurements, only the jitter is corrected: the dark counts ($<1\%$ of the peak count rate) remain in the data, and the peak reference correlations are diluted by them accordingly, to $g^{(2)}_\mathrm{ref}(\tau = 0)=1.85(1)$ at the pulse center.
The statistical floor of $\sigma_r$ of a comparison is the rms of half the difference between two random subsets comprising half of the realizations and averaged over 20 such splits \cite{Wolter2007}.
We quantify deviations by the relative deviation $\delta$ of the corrected CFs from the reference, and the precision by the relative standard deviation $\sigma_r=\sigma(g_S^{(2)})/\langle g_S^{(2)}\rangle$.

\subsection{Intensity noise correction}\label{sec:expNoise}

\subsubsection{ACF of super-Poissonian light with Poissonian noise}\label{sec:spcm}

\begin{figure}[t]
    \includegraphics[width=\columnwidth]{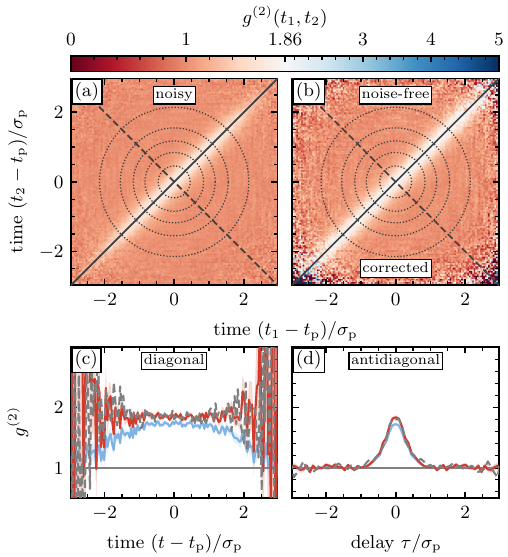}
    \caption{Two-time ACF measured with additive noise (a), noise-free reference and  noise-corrected above/below the diagonal (b). The color scale is centered at the reference value $g^{(2)}_\mathrm{ref}(\tau=0)=1.86$ (see Sec.~\ref{sec:setup}). The (dashed) lines in (a) and (b) mark the cuts shown in (c) and (d). (c) Diagonal cut $g^{(2)}(t,t)$ versus time and (d) antidiagonal cut through the pulse center ($t_1+t_2=2t_\mathrm{p}$) versus the delay $\tau=t_2-t_1$, for noisy (blue), noise-corrected (red), and noise-free data (gray, dashed); shaded: bootstrap uncertainty. Gaussian signal pulse of $\sigma_\mathrm{p}=2.5\,\tau_\mathrm{c}=\SI{17.5}{\micro\second}$ with a peak SNR of $R=13.5(2)$; $18\,529$ realizations. The dotted contour lines indicate the mean pulse shape.
    \label{fig:exp:noise:g2_maps:I}}
\end{figure}

Figure~\ref{fig:exp:noise:g2_maps:I}(a) shows the measured two-time ACF $g^{(2)}(t_1,t_2)$ of pseudo-thermal light when additive noise from a laser source [$g^{(2)}_n=1.001(4)$, measured between different time bins in the signal-free windows] is added. 
A comparison of the noise-free and corrected data is given in Fig.~\ref{fig:exp:noise:g2_maps:I}(b). Here the symmetry along the equal-time diagonal of the ACFs is used to display both datasets within one plot.
Diagonal and antidiagonal cuts through each of the two-time ACFs are shown in Fig.~\ref{fig:exp:noise:g2_maps:I}(c,d).
As we can see, the measured CF (blue) is always below the reference CF (gray) with deviations becoming larger for decreasing SNR in the pulse wings (c).

At the pulse peak, where the SNR is highest, each of the detectors registers signal photons at a rate of $2.19(6)\times10^5\,\mathrm{s^{-1}}$ on a noise background of $1.7(2)\times10^4\,\mathrm{s^{-1}}$ per detector. A realization contains $45.7(1)$ detected photons within the analyzed window and $8.5\times10^5$ in total.
After applying the correction (Sec.~\ref{sec:noiseCorrection}), the corrected equal-time $g^{(2)}(t)$ [red line in Fig.~\ref{fig:exp:noise:g2_maps:I}(c)] shows no significant residual dependence on the SNR [$\chi^2=0.89$ per degree of freedom (being one in our case of a constant fit)] 
between $R=0.17$ and $13.5$. Below $R\approx1$, however, the statistical uncertainties are large, so this test is only weakly sensitive to a residual dependence there, whereas the uncorrected ACF varies by a factor of $1.7$. For $R(t)\geq1.4$, the correction is determined to better than $|\delta|\leq 0.1$ relative deviation and agrees with the noise-free reference to within $\sigma_r\leq 0.1$ [red lines in Fig.~\ref{fig:exp:noise:g2_maps:I}(c,d)]. At $R\approx0.95$, the corrected CF deviates by $|\delta|\approx 0.21$ at a combined relative uncertainty of $\sigma_\mathrm{r} = 0.13$.

\begin{figure}[t]
    \includegraphics[width=\columnwidth]{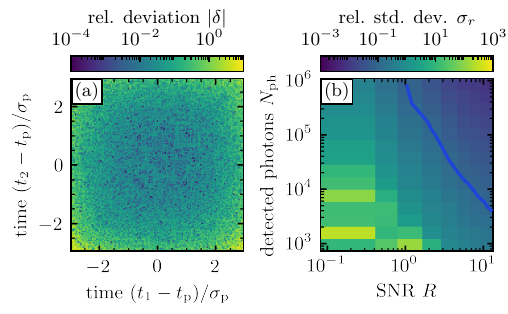}
    \caption{(a) Relative deviation $|\delta|$ between corrected $g_S^{(2)}(t_1,t_2)$ (Fig.~\ref{fig:exp:noise:g2_maps:I}) and the stationary noise-free reference $1+\gamma(t_2-t_1)$ (Sec.~\ref{sec:setup}). (b) Relative standard deviation $\sigma_r$ of the equal-time $g_S^{(2)}(t)$ vs SNR and number of detected photons $N_\mathrm{ph}$ (bootstrap over subsets of the realizations). The line marks $\sigma_r=0.1$.}
    \label{fig:exp:noise:g2_maps:Dev}
\end{figure}
This is further illustrated in Fig.~\ref{fig:exp:noise:g2_maps:Dev}(a), where we show the relative deviation $|\delta|$ between the noise-corrected $g_S^{(2)}(t_1,t_2)$ and the noise-free reference. Within $|t_{1,2}-t_\mathrm{p}|<1.5\,\sigma_\mathrm{p}$ the mean off-diagonal deviation is $\delta=-0.011$, comparable to the uncertainty of the reference value $g^{(2)}_\mathrm{ref}(\tau=0)$, with an rms of $0.030$, close to the statistical floor of $0.028$ given by the split-half scatter of the corrected map.
The deviation is thus dominated by the statistics of the noisy measurement. 
Figure~\ref{fig:exp:noise:g2_maps:Dev}(b) shows $\sigma_r$ of the equal-time $g_S^{(2)}(t)$ versus ten SNR intervals and different numbers of detected photons $N_\mathrm{ph}$. At this coarser binning a relative uncertainty of $0.1$ is reached for $R\gtrsim0.9$ with the full data set ($8.5\times10^5$ detected photons).
These results show that the effect of noise on the second-order CF can indeed be removed from the measured data. For a lower uncertainty of the noise-corrected CF, the required number of detected photons correspondingly increases with decreasing SNR.

To test whether the remaining deviations are purely statistical, i.e., whether the correction itself introduces any numerical error, and to determine the statistical uncertainties of the measured quantities the correction requires, we perform a Monte Carlo simulation of the experiment. 
For a detailed discussion of the employed methods and results see App.~\ref{sec:App:noise_numerics}.
The simulations reveal that we can achieve precision down to the statistical floor and no additional numerical uncertainties are introduced by the noise correction introduced in Sec.~\ref{sec:noiseCorrection}.
Furthermore, when measuring at small photon numbers one gets $\sigma_r\propto R^{-1}$ for $R\gtrsim1$ steepening towards $\sigma_r\propto R^{-2}$ for $R\ll1$ for our case of Poissonian noise and super-Poissonian signal. At larger photon numbers, shot noise becomes negligible. Here, $\sigma_r \propto R^{-1}$ scaling for Poisson noise. Noise exhibiting larger correlations adds a contribution scaling $\propto R^{-2}$. These scaling laws match the analytical estimation found for the presented case.

\subsubsection{CCF of a biphoton source}\label{sec:ccf}

As another example and practical application, we next demonstrate the correction for the CCF of a biphoton source based on spontaneous four-wave mixing in a double-$\Lambda$ system \cite{CHH22,CPH24}, which is often used to characterize heralded single-photon sources.
Correcting for additive noise in the CCF of two signals $I_i(x)=S_i(x)+N_i(x)$ ($i=1,2$), is already covered by the general theory in Sec.~\ref{sec:intensityNoise}. 
For noise that is independent between the two channels, the joint noise cumulant vanishes, $\kappa_{N_1N_2}=0$, and the noise only dilutes the correlations. Equation~\eqref{eq:kappaCorr} gives
\begin{equation}
    g_\mathrm{S,\times}^{(2)}(x_1,x_2)-1 = \frac{(1+R_1)(1+R_2)}{R_1R_2}\left[g_{I,\times}^{(2)}(x_1,x_2)-1\right].\label{eq:CCF}
\end{equation}
If only channel 1 carries noise ($R_2\to\infty$), this reduces to $g^{(2)}_{S,\times}-1=(1+R_1)(g^{(2)}_{I,\times}-1)/R_1$.

\begin{figure}[t]
    \includegraphics[width=\columnwidth]{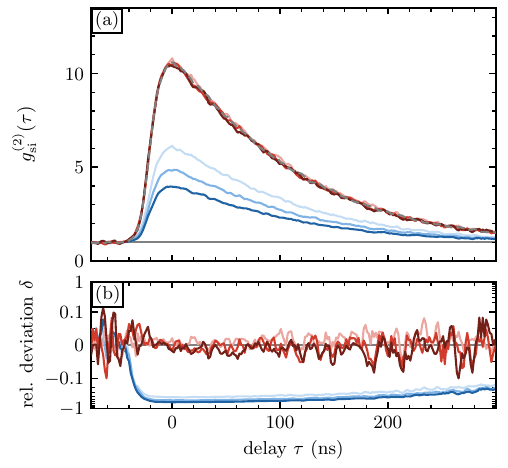}
    \caption{(a) CCF $g^{(2)}_\times(\tau)$ of biphotons for a noise/leakage-free reference (gray dashed line; mean of two runs) and with Poissonian leakage in the probe channel at $R_1 = \langle S_1\rangle/\langle N_1\rangle = (1.10$; $0.68$; $0.46$) and $R_2\to\infty$ (blue lines, light to dark). The corresponding corrected CCFs are shown by red lines. The thin gray line shows $g^{(2)}=1$. (b) Relative deviation $\delta$ of the noisy (blue) and corrected (red) curves from the reference for a symmetric-log axis, linear for $|\delta|<0.1$. 
    Data acquisition time $\SI{120}{\second}$ per run with $\approx2.7\times10^3$ detected pairs per second.}
    \label{fig:exp:CCF}
\end{figure}

In the experiment, signal and probe photons are detected by SPCMs (Excelitas, SPCM-AQRH-13-FC) and their coincidences (bin width of $\SI{4.8}{\nano\second}$) are normalized to the accidental coincidences far from the peak. Experimental CCF data are shown in Fig.~\ref{fig:exp:CCF}(a) for a biphoton wave packet of around $100~$ns temporal width.
For optimum conditions, the peak value is $g^{(2)}_\times\approx10.6$ (gray dashed line).
Slightly misaligning the polarizer separating the coupling laser from the probe adds laser leakage to the probe channel while keeping the biphoton rate constant. This lowers 
the probe channel SNRs resulting in smaller CCF values (blue lines) for three different SNRs.
Applying Eq.~\eqref{eq:CCF} to the noisy data, however, recovers the optimum conditions to a very high degree (red lines). The rms relative deviation between corrected and optimum CCFs between $-75$ to $\SI{300}{\nano\second}$ 
is $\delta<3.5\%$ [see red lines in Fig.~\ref{fig:exp:CCF}(b)] while the corrected peak CCF values deviate by $\delta\lesssim 2\%$ --partly beyond their statistical uncertainty of $\approx1\%$. 


\subsection{Temporal jitter correction}\label{sec:expJitter}

\subsubsection{ACF of super-Poissonian light with normally-distributed jitter}
\begin{figure}[tb]
    \includegraphics[width=\columnwidth]{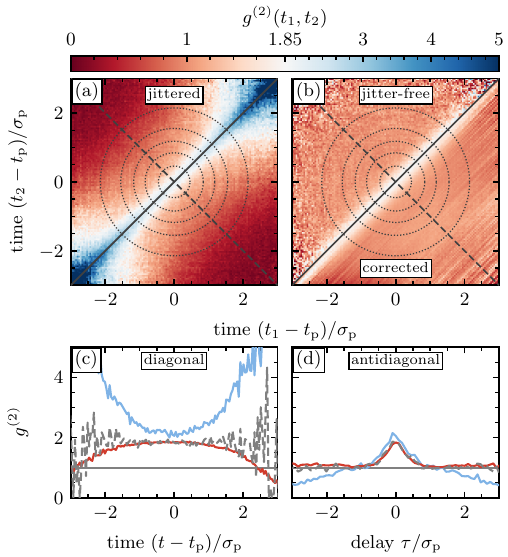}
    \caption{(a) Measured ACF $g^{(2)}(t_1,t_2)$ with jitter. (b) Jitter-free $g^{(2)}(t_1,t_2)$ above the diagonal and corrected $g_S^{(2)}(t_1,t_2)$ on and below it, with $j(t)$ estimated from the counts. The dotted contour lines indicate the mean pulse shape. The (dashed) lines in (a) and (b) mark the cuts shown in (c) and (d). (c) Diagonal cut $g^{(2)}(t,t)$ and (d) antidiagonal cut $g^{(2)}(t_\mathrm{p}-\tau/2,\,t_\mathrm{p}+\tau/2)$ versus the delay $\tau=t_2-t_1$, for jittered (blue), corrected (red), and jitter-free data (gray, dashed). $\sigma_\mathrm{p}=\sigma_\mathrm{j}=\SI{17.5}{\micro\second}$ and the color scale is centered at the value $g^{(2)}_\mathrm{ref}(\tau=0)=1.85$ (Sec.~\ref{sec:setup}).}
    \label{fig:exp:jitter:g2_maps}
\end{figure}

Figure~\ref{fig:exp:jitter:g2_maps}(a) shows the two-time ACFs of the pseudo-thermal light source, delayed randomly following a normal distribution of width $\sigma_\mathrm{j} = \sigma_\mathrm{p}$. A comparison of corrected and jitter-free ACFs is shown in (b). 
Cuts along the diagonal (antidiagonal) are shown in (c, d).
At the peak of the jitter-free pulse, each detector registers $0.18(1)$ detected photons per $\si{\micro\second}$ ($\approx5$ per coherence time on all detectors together), a realization contains $32.9(2)$ detected photons in average, and the background is negligible ($5.8(1)\times10^3\,\mathrm{s^{-1}}$ on all detectors).
The jitter produces the artifacts expected from Sec.~\ref{sec:temporalfluctuations}: apparent superbunching ($g^{(2)}>2$) on the diagonal in the wings of the pulse and antibunching ($g^{(2)}<1$) along the antidiagonal [Fig.~\ref{fig:exp:jitter:g2_maps}(b)]. 
The latter effect of a timing jitter was, e.g., observed in superfluorescent bursts triggered by vacuum fluctuations \cite{FFB25,BTL26}, where $g^{(2)}(t_1,t_2) < 1$ were reported for $t_1 \neq t_2$.
We correct the data for both cases discussed in Sec.~\ref{sec:temporalfluctuations}. In the first case, the programmed jitter distribution $j(t)$ is taken for deconvolution. In the second case, $j(t)$ is estimated from the jittered data itself: the mean arrival time of the detected photons of each realization, taken within three rms widths of the mean jittered pulse, estimates its delay and the histogram of these estimates serves as $j(t)$. In both cases, the RL iteration numbers are chosen from the reconvolution residual, without the reference (App.~\ref{sec:deconvolution}).

The deconvolution, Eq.~\eqref{eq:gkjf}, removes both artifacts [Fig.~\ref{fig:exp:jitter:g2_maps}(b)--(d), shown for the estimated $j(t)$]. For $\sigma_\mathrm{j}=\sigma_\mathrm{p}$, the relative rms deviation from the stationary jitter-free reference on the diagonal drops from $\delta_\mathrm{rms}=0.64$ to $0.044$ with the known $j(t)$, i.e., below the statistical floor of $0.052$, since the finite number of RL iterations acts as a regularization that also smooths part of the statistical noise (Table~\ref{tab:jitter}). With the estimated $j(t)$, $\delta_\mathrm{rms}$ only drops to $1.6$ times the floor: $j(t)$ is broadened by the scatter of the delay estimate (App.~\ref{sec:App:jitter_numerics}), and the deconvolution slightly overcorrects in the pulse wings, where the result is most sensitive to $\sigma_j$. There, the corrected diagonal falls below the reference and the antidiagonal rises above one [Fig.~\ref{fig:exp:jitter:g2_maps}(c,d)]. With the known $j(t)$, the corrected CF follows the reference out to $|t-t_\mathrm{p}|\approx2\,\sigma_\mathrm{p}$ on the diagonal. Beyond, where few photons are detected, both corrections deviate. The broadening matters most for weak jitter: for $\sigma_\mathrm{j}=0.4\,\sigma_\mathrm{p}$, the estimated $j(t)$ is $1.3$ times too broad and the deconvolution overcorrects, whereas the known $j(t)$ still reaches below the floor. For $\sigma_\mathrm{j}=\sigma_\mathrm{p}$, the corrected deviation stays within $0.8$--$1.6$ times the floor in both cases for $|t-t_\mathrm{p}|\approx2\,\sigma_\mathrm{p}$.

As in Sec.~\ref{sec:expNoise}, we use Monte-Carlo simulations and bootstrapping methods to investigate the numerical limits of the jitter correction. This analysis also includes the effect of the $j(t)$ estimation as well as the effect of the numerical deconvolution (see App.~\ref{sec:deconvolution}). A detailed discussion can be found in App.~\ref{sec:App:jitter_numerics}.
Most importantly the simulations reproduce the measured artifacts qualitatively and quantitatively. The main limiting factor (besides the available statistics) is the estimate of the jitter distribution and its width. 
For large jitter $\sigma_j \gtrsim 1.5\,\sigma_p$, the deconvolution becomes so ill-posed that the stopping criterion terminates too early, yielding deviations larger than the floor, whether the jitter distribution is exactly known or estimated. Small jitter only introduces a lower bound when the distribution is estimated due to the uncertainty introduced by the estimation. 

\section{Conclusion}\label{sec:conclusion}
We showed theoretically and experimentally how to extract the unperturbed, normalized $k^\mathrm{th}$-order multi-point CFs $g_S^{(k)}(x_1,\ldots,x_k)$ of a signal subject to additive noise and to jitter of its argument. Additive noise that is independent of the signal can be removed, whatever its statistics and mean, by measuring and subtracting the noise cumulants from those of the noisy signal order by order. This approach is an extension of previous work for equal points up to fourth order \cite{CKA69}. It requires an independent measurement of the cumulants of data and noise up to order $k$. 
Jitter is removed by deconvolving numerator and denominator of the CFs with the jitter distribution, either known or estimated from the data. This requires measurement of the unnormalized CFs $G^{(k)}$ and $G^{(1)}$. Both techniques are applicable to any random variable, order, and set of points.

To test the correction techniques experimentally, we conducted measurements of the second-order CFs of light fields using binary as well non-binary photo detectors.
For binary detectors, the equal-time ACF of pseudo-thermal light with Poissonian noise was recovered to within $10\%$ for $R\geq1.4$ and $8.5\times10^5$ detected photons. 
The CCF of a biphoton source was recovered to within $\lesssim 10\%$ down to $R=0.46$ for $3\times10^5$ detected photon pairs. 
For a non-binary detector and electronic noise of zero mean, the CF of a laser pulse was recovered to within $10\%$ down to $R=\langle S\rangle/\sigma_N=0.35$ ($10^4$ realizations).
Monte Carlo simulations of the binary detector experiment reproduce the measured uncertainties and show that the correction adds no error beyond the statistical floor. 
For correction of a timing jitter, using the known jitter distribution reaches the statistical floor for jitter distribution widths up to the pulse width. When the jitter distribution is estimated from the arrival times of the photons, however, it is accurate as long as the jitter far exceeds the scatter of the estimate. For weaker jitter, the resulting overcorrection is not reduced by more realizations and only in part by more detection events. 

We note several possible extensions of the here presented noise corrections. First, instead of a single, Poissonian noise source, multiple independent noise sources of different statistics can be treated as well. This is already covered by our correction, since their cumulants add. This holds also true for conditional CFs. 
Second, noise that is correlated with the signal can be treated by the same approach and is left for future work. Incoherent mixtures of photon-number distributions of different means \cite{LLM18,G19,G20} change the CFs in a different way and are not covered by the present correction.

\begin{acknowledgments}
The authors thank T. Halfmann for his continuous support and comments on the manuscript. TP acknowledges fruitful discussions with W. Els\"asser and S. G\"otzinger. 
This work was funded by the Deutsche Forschungsgemeinschaft (DFG, German Research Foundation, Project No. 410249930), the National Science and Technology Council, Taiwan, (Grants No. 115-2112-M-007 -027 -MY3), and the Taiwan Centers of Excellence program of the Ministry of Education.
During the process of this work, the authors used \textit{Claude Opus 5.5 and earlier models (Anthropic, 2026)} to assist with literature research, language editing and writing code for plotting and numerical simulations. The authors reviewed and verified all outputs that were generated by the AI and take full responsibility for the content of this work.
\end{acknowledgments}

\appendix

\section{Noise correction for the first-order CF \texorpdfstring{$g^{(1)}(t_1,t_2)$}{g(1)(t1,t2)}}\label{sec:g1Theory}
So far we focused on the CFs of order $k\geq2$ which apply to real-valued, non-interfering random variables. Additive noise can, however, also be removed from the first-order CF, e.g., relevant in optics where complex-valued electric fields exhibit interference. 
As before, we assume that the total detected random variable $X(x)=E(x)$ is composed of the signal of interest, $S(x)$, and the noise, $N(x)$, i.e.,
\begin{equation}
    E(x)=S(x)+N(x).\label{eq:Efields}
\end{equation}
The first order CF is defined as
\begin{align}
    g^{(1)}(x_1,x_2)&=\frac{\langle E(x_1) E^*(x_2)\rangle}{\left[\langle E(x_1) E^*(x_1)\rangle \langle E(x_2) E^*(x_2)\rangle\right]^{1/2}}\label{eq:g1General} \\
    &=\frac{\kappa_E(x_1,x_2)}{\sqrt{\kappa_E(x_1,x_1)\kappa_E(x_2,x_2)}},\label{eq:g1cumulants}
\end{align}
where the cumulant for the complex electric field is defined as $\kappa_E(x_i,x_j)=\langle E(x_i)E^*(x_j)\rangle-\langle E(x_i)\rangle\langle E^*(x_j)\rangle$ (note, that Eqn.~\eqref{eq:g1General} and \eqref{eq:g1cumulants} are equivalent due to the fact that $\langle E(x)\rangle=0$). Subsequently, the same properties of the cumulants as in Sec.~\ref{sec:cumulants} can be used to derive an equation similar to Eq.~\eqref{eq:g2ktnzn}.
We obtain
\begin{equation}
    \begin{split}
    g_S^{(1)}(x_1,x_2)=&\frac{1}{\left(R_1R_2\right)^{1/2}}\Big\{\left[\left(1+R_1\right) \left(1+R_2\right)\right]^{1/2}\\
    &\times g_I^{(1)}(x_1,x_2)-g^{(1)}_N(x_1,x_2)\Big\},\label{eq:g1ktnzn}
\end{split}
\end{equation}
where the SNR is defined in terms of the intensities (i.e., $R_i=\langle|S(x_i)|^2\rangle/\langle|N(x_i)|^2\rangle$).
This results in a correction that is similar to the corrected intensity ACF.

\section{Further examples of noise correction}\label{sec:App:furtherExamples}
\subsection{Experimental test for noise of zero mean}\label{sec:apd}

\begin{figure}[tb]
    \centering
    \includegraphics[width=1.\columnwidth]{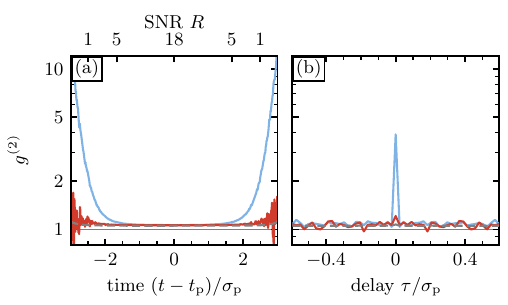}
    \caption{Second-order ACF correction with zero-mean electronic noise. Diagonal (a) and antidiagonal cuts (b) through $g^{(2)}(t_1,t_2)$. In (b), the point where $R=0.6$ is chosen and the delay is $\tau=t_2-t_1$. ACF values are shown for the measured noisy (blue), corrected (red), and the noise-free reference (gray, dashed). The SNR $R=\langle S\rangle/\sigma_N$ is given on the top axis in (a).}
    \label{fig:exp:apd}
\end{figure}

Having tested the correction for binary detectors with $\langle N \rangle \neq 0$ in Sec.~\ref{sec:expNoise}, we now test the correction for data recorded by a single, non-binary APD with $\langle N \rangle = 0$ as discussed in Sec.~\ref{sec:remarks}. 
The recorded data is split into two identical copies which are then shifted relative to each other to produce the different times $t_1$, $t_2$ for the two-time ACF.
We employ a coherent Gaussian pulse ($\sigma_\mathrm{p}=\SI{17.5}{\micro\second}$) as signal. The electronic noise ($\sigma_N=\SI{2.4}{\milli\volt}$ at $\SI{200}{\nano\second}$ binning) was recorded with the incident light blocked, and the noise-free reference at $R\approx250$. Approximately $10^4$ realizations were taken per measurement. 
The amplified output of the APD exhibits a small residual offset of $< 9.5~$mV. 
We thus subtract from each trace its mean in signal-free windows to yield $\langle N\rangle=0$. 
According to Eq.~\eqref{eq:g2_tau_noise}, the noise then only adds the term $G^{(2)}_n(t_1,t_2)/[\langle S(t_1)\rangle\langle S(t_2)\rangle]$, which equals $1/R^2(t)$ for equal times and is small elsewhere, since the noise is nearly white (correlations between different bins $\leq0.14\,\sigma_N^2$). 
Accordingly, the measured $g^{(2)}(t_1,t_2)$ deviates strongly only for equal times $t=t_1=t_2$ where $R\lesssim1$ 
[see blue line in Fig.~\ref{fig:exp:apd}(a)]. 
Subtracting the measured noise term recovers the noise-free $g^{(2)}(t)$ to within $\delta=10\%$ for $R\geq0.35$ [see red line in Fig.~\ref{fig:exp:apd}(a)]. On the diagonal of the $g^{(2)}(t_1,t_2)$ plot, the corrected values exceed the reference by up to $\delta=4.6\%$ at $R=0.35$, comparable to $g^{(2)}_\mathrm{ref}-1$ itself [see Fig.~\ref{fig:exp:apd}(b)]: an analog detector measures $\langle I^2\rangle$ rather than the factorial moment $\langle I(I-1)\rangle$. Thus, the shot noise of the signal itself, which is not contained in the noise measurement, remains at equal times leading to $g^{(2)}_\mathrm{ref}>1$. Correlating different photon-counting detectors would avoid this term. The statistical uncertainty of the corrected $g_S^{(2)}$ is obtained by creating subsamples of the realizations. Then, $\sigma_r$ scales as $R^{-2.15}$, close to the $R^{-2}$ scaling expected for noise with intensity fluctuations of its own (see App.~\ref{sec:App:noise_numerics})--in contrast to the $R^{-1}$ scaling of the binary detector data. Thus, the correction method yields the expected results also for $\langle N \rangle = 0$ in our test and was used to successfully retrieve the $g^{(2)}(t)$ of a noisy observable down to an SNR of $R=0.35$.

\subsection{Zero-delay CF from the noise-free delays}\label{sec:interpolation}
\begin{figure}[b]
    \centering
    \includegraphics[width=1.\columnwidth]{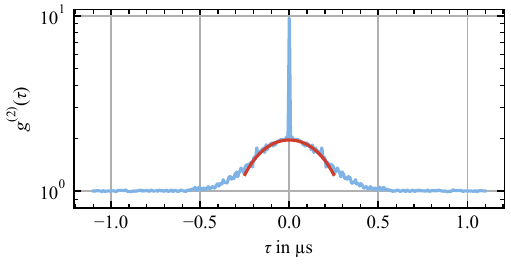}
    \caption{Second-order CF $g^{(2)}(\tau)$ of a thermal signal with zero-mean (Gaussian) noise (blue), and a quadratic fit to the latter (red), for $\tau_\mathrm{c}=100\,\tau_\mathrm{n}$ and $R=0.34$.}
    \label{fig:g2_tau_noise}
\end{figure}

After subtracting the mean noise (Sec.~\ref{sec:noiseCorrection}), the noise affects the CFs only within its own correlation time $\tau_n$: for $|\tau|\gg\tau_n$, $G^{(2)}_N(t,t+\tau)=0$ and, according to Eq.~\eqref{eq:g2_tau_noise}, $g_I^{(2)}(t,t+\tau)=g_S^{(2)}(t,t+\tau)$. For light of coherence time $\tau_\mathrm{c}\gg\tau_\mathrm{n}$ the CF $g^{(2)}(t,t+\tau)$ therefore exhibits a double-peak structure (Fig.~\ref{fig:g2_tau_noise}), and one can remove the part where noise plays a role ($|\tau|\lesssim\tau_\mathrm{n}$), interpolate between the remaining parts, and obtain an estimate of the zero-delay $g_S^{(2)}(t)$. If the shape of $g_S^{(2)}(\tau)$ is even known, one could fit this function to the data and can get its peak value from this fit. For the example shown in Fig.~\ref{fig:g2_tau_noise} the resulting $g_S^{(2)}(0)$ is $1.95$ as compared to the true value of $2$.
The great advantage of this technique is that it shows a significantly weaker dependence on the SNR. The main disadvantages are that it only works for $\tau_\mathrm{n}\ll\tau_\mathrm{c}$ and only provides the zero-delay CFs.

\section{Deconvolution algorithm}\label{sec:deconvolution}
We employ the Richardson-Lucy (RL) algorithm \cite{R72,L74} for deconvolution. For a measured, jitter-broadened quantity $y$, i.e., the numerator $G^{(2)}_\mathrm{J}$ or a mean trace $\langle I_\mathrm{J}\rangle$, and the jitter distribution $j$, the estimate is updated as
\begin{equation}
    x_{n+1}=\frac{x_n}{\bar j*1}\left[\bar j*\frac{y}{j*x_n}\right],\label{eq:RL}
\end{equation}
starting from a flat $x_0$. Here, $\bar j(x)=j(-x)$ is the mirrored distribution and the division by $\bar j*1$ corrects for points near the edges of the record, which receive less than the full weight of the distribution. For the numerator, the convolution acts along the diagonal only [see Eq.~\eqref{eq:GlauberCF}]. The RL algorithm keeps the estimate positive and converges. For noise-free data it converges to the maximum-likelihood solution while for noisy data later iterations increasingly fit the noise, so that the number of iterations acts as a regularization parameter. Since numerator and denominator differ in their structure and noise, we deconvolve them with separate iteration numbers $n_{G^{(2)}}$ and $n_{\langle I\rangle}$.

\begin{figure}[tb]
    \includegraphics[width=\columnwidth]{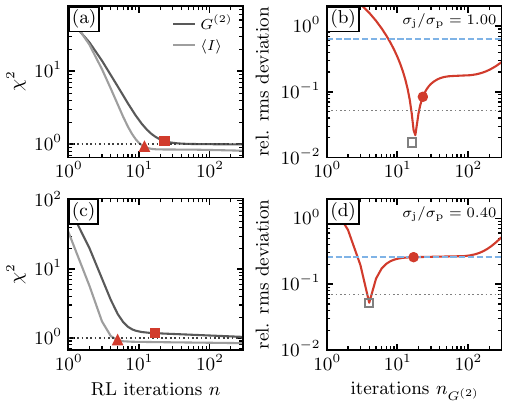}
    \caption{Reference-free choice of the RL iteration numbers for the measured data at $\sigma_\mathrm{j}/\sigma_\mathrm{p}=1.00$ (a,b) and $0.40$ (c,d), with $j(t)$ estimated from the counts (case B). (a,c) Reconvolution residual $\chi^2$, Eq.~\eqref{eq:chi2RL}, of the numerator $G^{(2)}$ (dark gray) and of the mean traces $\langle I\rangle$ (light gray) vs the number of RL iterations; red markers: chosen iteration numbers; dotted: $\chi^2=1$. (b,d) Check against the jitter-free reference, not available in practice: relative rms deviation of the corrected $g^{(2)}(t,t)$ vs $n_{G^{(2)}}$ at the chosen $n_{\langle I\rangle}$ (red), the chosen point (red circle), the optimum against the reference (gray square), the statistical floor of the jittered data (gray dotted), and the uncorrected deviation (blue dashed).}
    \label{fig:rl_stop}
\end{figure}

\textit{Choice of the iteration numbers.} A jitter-free reference is in real applications usually not available. We therefore judge each iteration by how well it reproduces the measured data when it is convolved with $j$ again,
\begin{equation}
    \chi^2(n)=\frac{1}{N}\sum_{x}\frac{\left[(j*x_n)(x)-y(x)\right]^2}{\sigma_y^2(x)}.\label{eq:chi2RL}
\end{equation}
The sum extends over the $N$ points at which the jittered mean signal exceeds $10\%$ of its maximum, with $\sigma_y^2$ the variance of the average over realizations, obtained from the scatter between the realizations. For the numerator we use its diagonal, which a common jitter broadens like a one-dimensional trace; for the denominator, $\chi^2$ is averaged over the detectors. $\chi^2(n)$ drops steeply while RL removes the broadening, and flattens once the reconvolved estimate describes the data to within its noise [Fig.~\ref{fig:rl_stop}(a,c)]. Further iterations then only fit the noise. We stop at the first $n$ beyond which $\chi^2$ cannot decrease by more than $\sqrt{2/N}$, the standard deviation of $\chi^2$, within 300 iterations. Requiring $\chi^2\leq1$ instead (discrepancy principle) stops the numerator too late, since $\chi^2$ falls below unity only once RL fits the noise.

\textit{Performance.} For $\sigma_\mathrm{j}=\sigma_\mathrm{p}$ and $j(t)$ estimated from the counts, the stopping criterion selects $(n_{G^{(2)}},n_{\langle I\rangle})=(23,12)$, and the corrected CF on the diagonal deviates from the reference by $\delta=0.084$, $1.6$ times the statistical floor of $0.052$. The iteration numbers optimized against the reference, which a real experiment cannot do, would give $\delta=0.017$, well below the floor, since the RL iterations also smooth the statistical noise [Fig.~\ref{fig:rl_stop}(b)]. With the known, programmed $j(t)$, the criterion selects $(17,10)$ and reaches $\delta=0.044$ (optimum: $0.024$). For $\sigma_\mathrm{j}=0.4\,\sigma_\mathrm{p}$, the estimated $j(t)$ is $1.3$ times too broad (Sec.~\ref{sec:expJitter}). The reconvolution residual cannot reveal this, and the full deconvolution overcorrects [Fig.~\ref{fig:rl_stop}(d)]. Only an early stop of the numerator, which can be identified only with the reference, would compensate the too broad $j(t)$. With the known $j(t)$, the stopping criterion selects $(7,3)$ and reaches $0.044$, below the statistical floor of $0.070$ (optimum: $0.033$). Simulations with the true $j(t)$ (App.~\ref{sec:App:jitter_numerics}) confirm that for jitter up to the pulse width, the criterion keeps the corrected $g^{(2)}$ within about twice the statistical floor, nearly as close as iteration numbers optimized against the reference. 
For moderate jitter it thus stays within about twice the floor whenever $j(t)$ is known accurately, and the limiting factor is the estimate of $j(t)$, not the choice of the iteration numbers. For stronger jitter, $\sigma_\mathrm{j}=1.5\,\sigma_\mathrm{p}$, the deconvolution is so ill-posed that $\chi^2$ flattens long before the deconvolved CF has converged. Hence, the stopping criterion stops too early, and the corrected CF deviates by $5$--$11$ times the statistical floor even with the true $j(t)$, compared to $1$--$3$ times for iteration numbers optimized against the reference. Neither a tighter tolerance nor a stopping criterion relative to the total decrease of $\chi^2$ removed this.
Lastly, we note that the residual measures self-consistency, not whether the kernel is correct. It cannot determine the width of $j(t)$ itself: a kernel narrower than the true one is compensated by a broader estimate and reproduces the data equally well (trivially so without any deconvolution), and a broader one only slightly worse. After convergence, $\chi^2$ thus rises weakly and monotonically with the assumed width and has no minimum at its true value, so that the too broad $j(t)$ for estimated $j(t)$ cannot be corrected this way.

\section{Numerical simulations}\label{sec:App:numerics}
We employ Monte-Carlo simulations to investigate the statistical limitations of the presented methods and verify whether those limitations actually constitute the limiting factor in practice\footnote{We used Claude Opus 5.5 to check and improve our analysis and simulation code}.
The pseudo-thermal light source is modeled by a weighted mixture of two additive fields of different mean photon number, each exhibiting thermal, i.e., Bose-Einstein statistics. Note that such mixing of thermal fields yields $1.5 \leq g^{(2)} \leq 2$ depending on the mixing ratio [see Eq.~\eqref{eq:g2ktnzn}]. In our case, the ratio is adjusted to yield an intrinsic $g^{(2)}(0)=1.86$ reproducing the measured value. 

\subsection{Simulation and statistical limits of the noise correction}\label{sec:App:noise_numerics}
For each of the detectors, counts are drawn from the joint distribution whose rate is the sum of the signal (scaled to the measured signal rate of that detector), and a constant noise rate equal to the measured mean noise of that detector, i.e., the coherent noise light plus the detector's dark counts. This way, signal and noise add incoherently as photons. All parameters are taken from the measured data rather than fitted, and the simulated data are evaluated by the identical analysis code.

\begin{figure}[t]
    \includegraphics[width=\columnwidth]{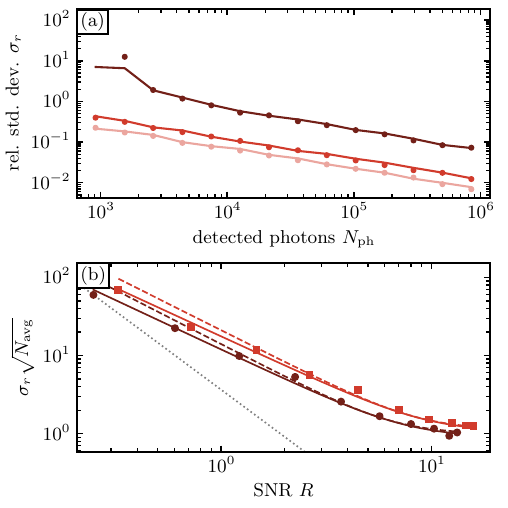}
    \caption{Relative standard deviation $\sigma_r$ of the corrected equal-time $g_S^{(2)}$. (a) $\sigma_r$ vs detected photons $N_\mathrm{ph}$, measured (markers) and simulated (lines), for the data set of Fig.~\ref{fig:exp:noise:g2_maps:I} in three SNR intervals, $R=1.2$, $5.7$, and $12.2$ (dark to light red). (b) Measured $\sigma_r\sqrt{N_\mathrm{avg}}$ vs SNR $R$ for the data set of Fig.~\ref{fig:exp:noise:g2_maps:I} (circles, dark red; peak $R=13.5$) and a second data set (squares, red; peak $R=16.3$), with fits of $\sigma_r=\sqrt{c_0^2+(c_1R^{-\beta})^2}/\sqrt{N_\mathrm{avg}}$ to the measured (solid) and simulated data (dashed) in the color of each data set, and, for comparison, the scaling $\sigma_r\propto R^{-2}$ expected for count rich data when the intensity fluctuations of the noise itself, rather than the photon shot noise, dominate the uncertainty (gray dotted).}
    \label{fig:sim:noise}
\end{figure}

The simulations reproduce the measurement without free parameters. The agreement within the statistical uncertainties was verified for all relevant measured quantities. A detailed comparison of numerical and experimental results for two different data sets is given in Fig.~\ref{fig:sim:noise} and Table~\ref{tab:comparison} (App.~\ref{sec:comparison}.
The simulated and measured uncertainties match to within $<10\%$.

The uncertainty of the corrected $g_S^{(2)}$ has two contributions that add in quadrature: a floor $c_0$, set by the intensity fluctuations of the signal itself and independent of the SNR, and the photon shot noise, which grows towards small SNRs as $R^{-\beta}$. Fits of $\sigma_r=\sqrt{c_0^2+(c_1R^{-\beta})^2}/\sqrt{N_\mathrm{avg}}$, with $N_\mathrm{avg}$ the number of realizations [orange lines in Fig.~\ref{fig:sim:noise}(b)] give a floor $c_0\approx1$ for measurement and simulation, close to the statistical limit of a thermal signal, and $\beta\approx1.3$ (Table~\ref{tab:comparison}). Over the measured SNR range, $\sigma_r\sqrt{N_\mathrm{avg}}$ thus falls approximately as $R^{-1}$,
so that the number of realizations required for a given precision grows only as $\approx R^{-2}$ towards small SNRs.\newline \noindent
The simulation thus reproduces both the corrected CFs and their measured uncertainties. The correction therefore introduces no systematic error detectable at our level of precision and the remaining deviations from the noise-free reference are statistical. This is expected, as the correction is algebraic, so that any remaining deviation is statistical as long as the conditions of additivity, independence of signal and noise, and same measurement conditions are fulfilled. This contrasts with the jitter correction (Sec.~\ref{sec:expJitter}), whose iterative deconvolution acts as a regularization and can itself bias the result.

\textit{Limits of the noise correction.} For the  case of a thermal super-Poissonian signal ($g^{(2)}(0)=2$), close to the investigated case, and Poissonian noise, the statistical uncertainty $\sigma_r$ of the second-order CF, measured by $M$ binary detectors, follows analytically from the moments of the detected photon number (for large $N_\mathrm{avg}$ and known mean noise),
\begin{equation}
    \sigma_r^2N_\mathrm{avg}\approx1+\frac{2}{\mu_S}\left(1+\frac{1}{R}\right)+\frac{M}{M-1}\,\frac{1}{\mu_S^2}\left(1+\frac{1}{R}+\frac{1}{2R^2}\right),\label{eq:sigmaLimit}
\end{equation}
with $\mu_S$ being the mean number of detected signal photons per bin. Equation~\eqref{eq:sigmaLimit} describes the variance of $g^{(2)}$ and follows from the joint distribution and the assumption of balanced detection probabilities.
The first term is the floor $c_0$ from above, set by the intensity fluctuations of the signal. The others represent shot noise. For $\mu_S\ll1$, the correction costs a factor $\sqrt{1+1/R+1/(2R^2)}$ in precision compared with a noise-free measurement of the same signal. At a fixed noise level, where $\mu_S\propto R$, these shot-noise terms yield $\sigma_r\propto R^{-1}$ for $R\gtrsim1$, steepening towards $R^{-2}$ for $R\ll1$, where the shot noise of the noise photons themselves dominates. More detection events reduce both. For $\mu_S\gg1$, where shot noise is negligible, Poissonian noise costs nothing and about $10^2$ realizations suffice irrespective of $R$, whereas noise fluctuating beyond shot noise adds a contribution $\propto R^{-2}$ to $\sigma_r$ that more detection events do not reduce (App.~\ref{sec:apd}). 
Including $M$ as a free parameter in the setup, where $M=2$ is the typical case, has the following reason: For the second-order CFs, two-fold coincidences between different detectors have to be recorded. However, a setup of $M$ binary detectors can register only the fraction $1-1/M$ of incident photon pairs, which causes the factor $\sqrt{M/(M-1)}$ in Eq.~\eqref{eq:sigmaLimit} for regimes where shot noise dominates (small $\mu_S$ and $R$). 
Hence it becomes clear that using more binary detectors is beneficial, with the ideal case being a number resolving detector ($M\to\infty$). 
We confirmed Eq.~\eqref{eq:sigmaLimit} by correlating only two of the $M=4$ SPCM detectors used in our measurements. This raised $\sigma_r$ by up to a factor of $1.26$, as expected from Eq.~\eqref{eq:sigmaLimit} (see Table~\ref{tab:comparison}).

\subsection{Simulation and statistical limits of the jitter correction}\label{sec:App:jitter_numerics}

As for the noise correction, we simulate the jitter correction with parameters taken from the jitter-free reference measurement: a two-mode thermal field of $\tau_\mathrm{c}=\SI{7}{\micro\second}$ (intrinsic $g^{(2)}(0)=1.86(1)$, which the measured detector background dilutes to the observed $1.85$), the measured count rates and backgrounds of the four detectors, and random delays according to the programmed widths. The simulated data are evaluated identically to the experimental data, including the estimate of $j(t)$ from the counts.
The simulation reproduces the measured artifacts and their magnitude, including the narrowing of the jittered pulse by the finite recording time (Table~\ref{tab:comparison}).

\begin{figure}[!hbt]
    \includegraphics[width=\columnwidth]{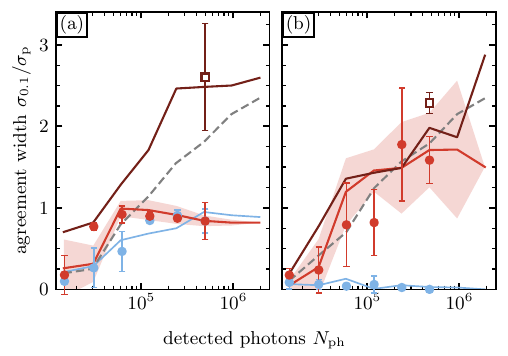}
    \caption{Agreement width $\sigma_{0.1}/\sigma_\mathrm{p}$ of $g^{(2)}(t,t)$ vs the number of detected photons $N_\mathrm{ph}$ in the jittered data set for (a) $\sigma_\mathrm{j}/\sigma_\mathrm{p}=0.40$ and (b) $\sigma_\mathrm{j}/\sigma_\mathrm{p}=1.00$. Lines: simulation, corrected in case B (red; band: standard deviation over four independent simulated data sets of each size, or over the two and one data sets that fit into the simulated pool at the two largest sizes) and case A (dark red), and uncorrected (thin blue); gray dashed: statistical limit (App.~\ref{sec:App:jitter_numerics}). Markers: measurement, corrected in case B (red circles) and case A (open dark-red squares, full data set only), and uncorrected (blue); the largest $N_\mathrm{ph}$ is the full data set (bootstrap uncertainty), smaller ones are means over disjoint subsets of the realizations (standard deviation). Jitter-free and jittered data sets are scaled together at their measured size ratio.}
    \label{fig:sim:jitter}
\end{figure}

To quantify the required number of detected photons $N_\mathrm{ph}$, we define the agreement width $\sigma_{0.1}$ as the distance from the pulse center out to which $g^{(2)}(t,t)$ stays within a relative deviation of $0.1$ of the jitter-free reference. Figure~\ref{fig:sim:jitter} shows $\sigma_{0.1}$ versus $N_\mathrm{ph}$, together with the statistical limit obtained by comparing an uncorrected jitter-free data set of the same size with the stationary reference of an independent one. 
At the measured $N_\mathrm{ph}\approx5\times10^5$, measured and simulated agreement widths agree within the spread of a single simulated data set for both cases and both jitter widths (Table~\ref{tab:comparison}).
Disjoint subsets of the measured realizations follow the simulated dependence down to $10^4$ detected photons (Fig.~\ref{fig:sim:jitter}). Using the known $j(t)$, the corrected width reaches the statistical limit of the unsmoothed jitter-free data. For $\sigma_\mathrm{j}=0.4\,\sigma_\mathrm{p}$ even exceeds the limit, since the RL iterations smooth part of the statistical noise (Sec.~\ref{sec:expJitter}): an agreement width of $1\,\sigma_\mathrm{p}$ requires $\approx4\times10^4$ detected photons, compared to $\approx9\times10^4$ for the statistical limit. With the estimated $j(t)$, the same holds for $\sigma_\mathrm{j}=\sigma_\mathrm{p}$ up to an agreement width
of $1.5\sigma_\mathrm{p}$. In contrast, for $\sigma_\mathrm{j}=0.4\,\sigma_\mathrm{p}$ the width saturates at $0.8$--$0.9\,\sigma_\mathrm{p}$, no better than without correction, and additional realizations do not help.

\textit{Limits of the jitter correction.} Unlike the noise correction, the jitter correction has no closed-form uncertainty, since the RL deconvolution is nonlinear and regularized by the number of iterations. Its statistics are therefore inferred from simulations. With a known $j(t)$, the deconvolution itself costs no precision for jitter up to the pulse width (Fig.~\ref{fig:sim:jitter}). Even for noise-free classical intensities, it recovers the jitter-free $g^{(2)}(t,t)$ only out to $\sim1.5\,\sigma_\mathrm{p}$, limited at the pulse edges by the RL algorithm itself due to the low count rates in this region. 
For strong jitter, $\sigma_\mathrm{j}\gtrsim1.5\,\sigma_\mathrm{p}$, the deconvolution becomes too ill-posed for the reconvolution criterion (App.~\ref{sec:deconvolution}). When estimating $j(t)$ from the data, the delay estimated for an individual realization is subject to an uncertainty, i.e. a scatter $s$. This scatter is mainly set by the intensity fluctuations of the signal and partly by the photon statistics ($s\approx0.35\,\sigma_\mathrm{p}$ here), which broadens $j(t)$ to a width of $\approx(\sigma_\mathrm{j}^2+s^2)^{1/2}$ for Gaussian distributions. The estimate is thus accurate for $\sigma_\mathrm{j}\gg s$, whereas for weaker jitter it leads to to an overcorrection (see Table~\ref{tab:jitter}) that only more photons per realization, not more realizations, can reduce.
\begin{table}[tb]
\caption{Relative rms deviation $\delta_\mathrm{rms}$ of the jitter-corrected $g^{(2)}$ from the stationary jitter-free reference within the pulse, for the programmed (case A) and the estimated $j(t)$ (case B); $\approx5\times10^5$ detected photons each. Floor: split-half scatter of the jittered data (Sec.~\ref{sec:setup}).}
\label{tab:jitter}
\begin{ruledtabular}
\begin{tabular}{llcccc}
$\sigma_\mathrm{j}/\sigma_\mathrm{p}$ & & uncorr. & case A & case B & floor \\
\hline
$1.0$ & diagonal & $0.64$ & $0.044$ & $0.084$ & $0.052$ \\
      & map      & $0.53$ & $0.081$ & $0.075$ & -- \\
$0.4$ & diagonal & $0.26$ & $0.044$ & $0.27$  & $0.070$ \\
      & map      & $0.23$ & $0.056$ & $0.27$  & -- \\
\end{tabular}
\end{ruledtabular}
\end{table}

\subsection{Comparison of measurement and simulation}\label{sec:comparison}
We here present a detailed quantitative comparison of numerical and experimental results as to support our claims above, i.e. the corrections being limited by statistics.

Table~\ref{tab:comparison} compares the measured quantities with the Monte Carlo simulations of the experiments (Secs.~\ref{sec:App:noise_numerics} and \ref{sec:App:jitter_numerics}), whose parameters (coherence time, pulse shapes, intrinsic zero delay $g^{(2)}$, detection ratios, count rates, number of realizations and SNR per detector), are all taken from the measured data to match the experiment. Two quantities were not simulated, the effect of the number of detectors and the scaling of $\sigma_r$ for the analog APD; they are compared with analytic predictions instead.
\begin{table}[htb]
    \caption{Measured vs simulated (or analytically expected) quantities. Noise correction: set~1 has a peak SNR of $13.5$ ($18\,529$ realizations), set~2 of $16.3$ ($13\,104$ realizations); $c_0$ and $\beta$ are from fits of $\sigma_r=\sqrt{c_0^2+(c_1R^{-\beta})^2}/\sqrt{N_\mathrm{avg}}$. Jitter correction: cases A and B use the programmed and the estimated $j(t)$; agreement widths $\sigma_{0.1}$ at the measured $N_\mathrm{ph}\approx5\times10^5$, measured with bootstrap uncertainty, simulated with the spread of a single simulated data set in parentheses; the statistical limit refers to uncorrected jitter-free data of the same size.}
    \label{tab:comparison}
    \begin{ruledtabular}
    \begin{tabular}{lcc}
        & measured & simulated / model \\
    \hline
        \multicolumn{3}{l}{\textit{Additive noise, SPCMs (Sec.~\ref{sec:spcm}, App.~\ref{sec:App:noise_numerics})}}\\
        peak SNR $R$, set 1 & $13.54$ & $13.61$ \\
        photons per realization & $45.7$ & $45.7$ \\
        $g_S^{(2)}(t,t)$, set 1 & $1.848$ & $1.852$ \\
        $g_S^{(2)}(t,t)$, set 2 & $1.862$ & $1.880$ \\
        map, rms difference\footnotemark[1] & \multicolumn{2}{c}{$0.042$} \\
        $\sigma_r$ sim./meas., set 1 & \multicolumn{2}{c}{$1.09$ ($1.03$)\footnotemark[2]} \\
        $\sigma_r$ sim./meas., set 2 & \multicolumn{2}{c}{$1.02$ ($0.97$)\footnotemark[2]} \\
        floor $c_0$, set 1 / 2 & $0.89$ / $1.04$ & $0.99$ / $1.12$ \\
        exponent $\beta$, set 1 / 2 & $1.26$ / $1.24$ & $1.38$ / $1.35$ \\
        log-log slope, $\sigma_r$ vs $R$ & $-1.0$ & $-1.1$ to $-1.2$ \\
        $\sigma_r$, 2 groups / 4 detectors\footnotemark[3] & $1.10$--$1.26$ & $1.22$\footnotemark[4] \\
    \hline
    \multicolumn{3}{l}{\textit{Zero-mean noise, analog APD (App.~\ref{sec:apd})}}\\
    scaling of $\sigma_r$ with $R$ & $R^{-2.15}$ & $R^{-2}$\footnotemark[5] \\
    \hline
    \multicolumn{3}{l}{\textit{Jitter, $\sigma_\mathrm{j}=0.4\,\sigma_\mathrm{p}$ (Sec.~\ref{sec:expJitter}, App.~\ref{sec:App:jitter_numerics})}}\\
    pulse broadening\footnotemark[6] & $-0.9\%$ & $-0.6\%$ \\
    $\sigma_{0.1}/\sigma_\mathrm{p}$, uncorrected & $0.84\pm0.15$ & $0.95$ \\
    $\sigma_{0.1}/\sigma_\mathrm{p}$, case A & $2.60\pm0.65$ & $2.48$ ($0.26$) \\
    $\sigma_{0.1}/\sigma_\mathrm{p}$, case B & $0.84\pm0.23$ & $0.84$ ($0.06$) \\
    $\sigma_{0.1}/\sigma_\mathrm{p}$, statistical limit & -- & $1.82$ \\
    \hline
    \multicolumn{3}{l}{\textit{Jitter, $\sigma_\mathrm{j}=\sigma_\mathrm{p}$}}\\
    pulse broadening\footnotemark[6] & $-4.3\%$ & $-4.2\%$ \\
    $\sigma_{0.1}/\sigma_\mathrm{p}$, uncorrected & $0.00\pm0.04$ & $0.03$ \\
    $\sigma_{0.1}/\sigma_\mathrm{p}$, case A & $2.29\pm0.13$ & $1.98$ ($0.45$) \\
    $\sigma_{0.1}/\sigma_\mathrm{p}$, case B & $1.58\pm0.29$ & $1.71$ ($0.46$) \\
    $\sigma_{0.1}/\sigma_\mathrm{p}$, statistical limit & -- & $1.79$ \\
    \end{tabular}
    \end{ruledtabular}
\footnotetext[1]{Between measured and simulated corrected maps, within $|t_{1,2}-t_\mathrm{p}|<\sigma_\mathrm{p}$.}
\footnotetext[2]{In parentheses: for $R>2$.}
\footnotetext[3]{Ratio of $\sigma_r$ for $R\geq0.6$; it falls towards the pulse center, where the floor $c_0$ contributes.}
\footnotetext[4]{Eq.~\eqref{eq:sigmaLimit} in the shot-noise limit: $M$ detectors cost a factor $\sqrt{M/(M-1)}$, so that $M=2$ instead of $4$ gives $\sqrt{(2/1)/(4/3)}=\sqrt{1.5}$.}
\footnotetext[5]{Expected for noise with intensity fluctuations of its own, whose subtracted term is $1/R^2$ on the diagonal (App.~\ref{sec:App:noise_numerics}).}
\footnotetext[6]{Deviation of the rms width of the mean jittered pulse from $\sqrt{\sigma_\mathrm{p}^2+\sigma_\mathrm{j}^2}$, owing to the finite record.}
\end{table}

\end{document}